\documentclass[10pt,letterpaper,twocolumn]{article}
\usepackage{flushend,microtype,graphicx,booktabs,enumitem}
\usepackage[letterpaper,left=0.77in,textwidth=6.75in,top=0.93in,
            textheight=9in,headheight=12pt,headsep=8pt,footskip=25pt]{geometry}
\usepackage{times}
\usepackage{titlesec}
\usepackage{fancyhdr}
\usepackage{algorithm,algorithmic}
\usepackage[round,authoryear]{natbib}
\usepackage{caption,xcolor}

\setlist{topsep=4pt,itemsep=2pt,parsep=2pt}
\titleformat{\section}{\large\bfseries\raggedright}{\thesection.}{0.45em}{}
\titleformat{\subsection}{\normalsize\bfseries\raggedright}{\thesubsection.}{0.45em}{}
\titlespacing*{\section}{0pt}{9pt}{2pt}
\titlespacing*{\subsection}{0pt}{7pt}{1pt}
\titlespacing*{\paragraph}{0pt}{6pt}{0.75em}
\setcitestyle{citesep={;},aysep={,},yysep={;}}
\renewenvironment{abstract}
  {\begingroup{\centering\large\bfseries Abstract\par}\vspace{3pt}%
   \begin{list}{}{\setlength{\leftmargin}{1.8em}\setlength{\rightmargin}{1.8em}%
                  \setlength{\topsep}{0pt}\setlength{\parsep}{0pt}}\item\relax}
  {\end{list}\endgroup\vspace{5pt}}

\usepackage{amsmath,amssymb,mathtools,amsthm}
\usepackage[hyperfootnotes=false]{hyperref}
\definecolor{paperlink}{rgb}{0,0,0.45}
\newcommand{\papertitle}{SKS: Speculative Kernel Search with Budget-Aware Backup Valuation}
\hypersetup{
  pdftitle={\papertitle},
  pdfauthor={Yifan Wu, Yufeng Zhang, Kenli Li},
  pdfsubject={Preprint on GPU kernel optimization},
  pdfkeywords={GPU kernel optimization, inference-time search, program optimization},
  colorlinks=true,allcolors=paperlink
}

\theoremstyle{plain}
\newtheorem{theorem}{Theorem}
\newtheorem{proposition}{Proposition}
\newtheorem{corollary}{Corollary}
\theoremstyle{definition}
\newtheorem{definition}{Definition}

\newcommand{\E}{\mathbb{E}}
\newcommand{\Ind}{\mathbb{I}}

\begin{document}
\twocolumn[{
  \centering
  \vspace*{7pt}
  {\Large\bfseries \papertitle\par}
  \vspace{9pt}
  {\normalsize\bfseries Yifan Wu\quad Yufeng Zhang\textsuperscript{*}\quad Kenli Li\par}
  \vspace{2pt}
  {\small College of Computer Science, Hunan University, Changsha 410082, China\par}
  {\small\hypersetup{hidelinks}%
   \mbox{\{\href{mailto:wuyf@hnu.edu.cn}{wuyf},\href{mailto:yufengzhang@hnu.edu.cn}{yufengzhang},\href{mailto:lkl@hnu.edu.cn}{lkl}\}@hnu.edu.cn}\par}
  \vspace{0.22in}
}]
\thispagestyle{plain}
{\renewcommand{\thefootnote}{}%
 \footnotetext{\hspace*{-\footnotesep}\textsuperscript{*}Corresponding author: Yufeng Zhang. \textit{Preprint.}}}

\begin{abstract}
LLM-driven GPU kernel optimization must explore interacting
transformations under a finite budget. Individual edits provide
intermediate feedback, but strictly improving search may miss
joint benefits. Composite edits explore these interactions
directly, yet failed proposals may discard useful partial
implementations. We propose Speculative Kernel Search (SKS),
which combines fine-grained optimization with composite
exploration and executable backup preservation. From a single
generation response, SKS constructs a primary implementation
(Main) and at most one independently testable Backup from
generator-designated core edits. Its budget-aware scoring
combines immediate utility with the Backup's incremental
continuation value, taking into account the chance that Main misses its target
and the remaining budget. We derive a Backup's incremental value in the final slot
and identify when the proposal score captures it. On 59
KernelBench tasks with at most 20 slots each, SKS achieves
a $2.196\times$ geometric mean speedup over PyTorch eager
and reaches at least $1.05\times$ on 37 tasks. SKS outperforms
six baselines on both metrics. Of 133 tested backups, 11
improve the incumbent, and four tasks first reach the target
through a backup. In decision replay, continuation-aware scoring changes proposal rankings.
\par\noindent\href{https://github.com/wyffffff/speculative-kernel-search}{SKS project repository on GitHub}.
\end{abstract}

\section{Introduction}
\label{sec:introduction}

High-performance GPU kernels are essential for efficient training
and inference in deep learning systems
\citep{dao2022flashattention,ouyang2025kernelbench,tillet2019triton}.
Finding efficient implementations requires exploring interacting
transformations involving data layout, memory access, scheduling,
and operator fusion
\citep{vasilache2018tensor,wu2025mirage}.
Traditional systems such as TVM and Ansor use structured search
spaces and learned cost models
\citep{chen2018tvm,chen2018learning,zheng2020ansor}.
Recent LLM-driven approaches enable source-level kernel generation
and iterative optimization using execution feedback
\citep{ouyang2025kernelbench,tariq2025peak,jaber2026autokernel}.
However, code generation and GPU evaluation remain costly,
which makes efficient search difficult under a fixed budget
\citep{guo2026specgen}.

\begin{figure*}[t]
    \centering
    \includegraphics[width=\textwidth]
    {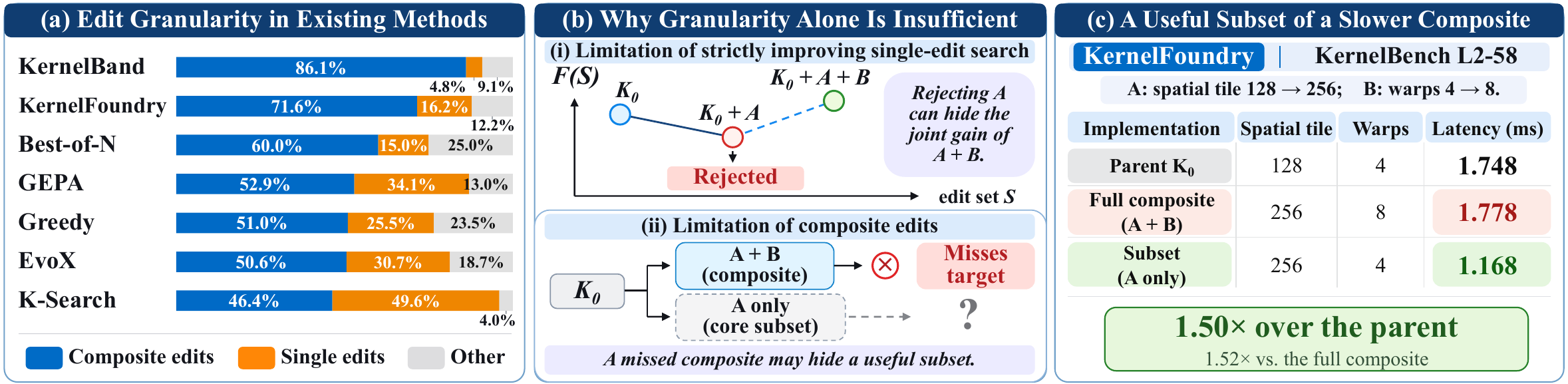}
    \caption{
    Motivation for SKS.
    (a) Estimated edit-granularity distributions across seven methods and
    baselines. ``Other'' includes unclassifiable edits and rewrites with
    no identifiable substantive change.
    (b) In (i), strictly improving search can reject
    an edit before its joint benefit emerges ($F(S)$ is log-speedup for
    edit set $S$). In (ii), a composite can miss its target even when a subset
    is useful.
    (c) A composite edit and its tile-only subset in a KernelFoundry
    search on KernelBench L2-58.
    }
    \label{fig:sks-motivation}
\end{figure*}

Existing LLM-driven kernel search systems employ diverse strategies,
including evolutionary search, hardware-aware resource allocation,
and multi-step planning
\citep{wiedemann2026kernelfoundry,ran2026kernelband,cao2026ksearch}.
Their search trajectories exhibit two common edit granularities:
\emph{individual edits}, which apply a single program transformation,
and \emph{composite edits}, which combine multiple transformations
within one candidate.
We analyze 7,628 normalized parent--candidate code pairs across
seven methods and baselines. Source-level rules classify
identifiable changes, while blind reviews of 20 unclassified
pairs per method estimate the remaining distributions.
Figure~\ref{fig:sks-motivation}(a) shows that both granularities
occur across all seven methods, although their proportions vary.

Individual and composite edits explore the space in different ways, but neither is sufficient on its own under a finite
search budget. Individual edits offer fine-grained control and
intermediate execution feedback. However, strictly improving
single-edit search may reject a transformation whose benefit
emerges only through subsequent interactions
(Figure~\ref{fig:sks-motivation}(b)(i))
\citep{cao2026ksearch}.
Composite edits can explore such interactions directly, without
requiring each transformation to improve independently.
The full composite may fail validation or miss its performance target.
Its execution feedback alone does not reveal whether a subset of the
proposed transformations could yield a better implementation
(Figure~\ref{fig:sks-motivation}(b)(ii)).

This limitation also occurs in practical search trajectories.
As shown in Figure~\ref{fig:sks-motivation}(c), a composite
proposal from KernelFoundry on KernelBench L2-58 jointly increases
the spatial tile size and the number of warps. Together, these changes raise latency
from 1.748 ms to 1.778 ms. However, retaining only the
spatial-tile modification reduces latency to 1.168 ms,
achieving a $1.52\times$ speedup over the full composite.
This demonstrates that an unsuccessful composite does not
imply that all its constituent edits are unhelpful.
Discarding the entire composite may lose valuable optimization
opportunities. Generating the subsets again or testing every subset
also costs resources. The key challenge is
therefore to preserve fine-grained optimization while exploring joint
transformations. It also requires retaining potentially valuable executable
subsets and choosing which to test under a limited search budget.

We propose \textbf{Speculative Kernel Search (SKS)}, a
budget-aware method combining fine-grained optimization,
joint exploration, executable backup preservation, and
continuation-aware selection.
SKS accommodates different edit granularities by selecting
among composite proposals, local refinements, architectural
alternatives, and stored backups.
These are controller-level search actions rather than
source-level edit categories, and newly generated
implementations may involve different edit granularities.
In designated-core mode, one generation response provides
the complete implementation (\emph{Main}) and labels its edits
as \texttt{core} or \texttt{extra}.
After source checks, SKS reconstructs the designated core
from the same parent used for Main. This produces an independently testable
\emph{Backup} without another generation call.
Main is tested first. If it fails validation or misses
the backup-admission threshold, the reconstructed Backup
becomes eligible for subsequent selection.
Before selecting a composite proposal, SKS combines its
estimated immediate utility with the prospective Backup's
incremental continuation value relative to direct refinement
or architectural exploration.
This value accounts for the probability of a primary miss
and the remaining validation budget.
An admitted Backup must subsequently compete with newly
generated proposals and other available actions for a
validation slot, rather than being evaluated automatically.

We characterize composite-search reachability, backup option
value, and finite-budget decision loss.
On 59 KernelBench tasks with at most 20 candidate slots each,
SKS achieves a $2.196\times$ geometric mean speedup over
PyTorch eager and reaches at least $1.05\times$ speedup on
37 tasks. SKS ranks first on both measures among the evaluated
methods.
It also achieves the highest geometric mean speedup on
Level~1 and the highest target coverage on both Level~1
and Level~2.
Among 133 evaluated backups, 75 pass correctness checks,
11 improve the incumbent, and four tasks first reach the
target through a retained backup.
Decision replay further shows that continuation-aware scoring
changes action preferences at recorded search states.

Our contributions are threefold:
\begin{enumerate}[leftmargin=*,nosep]

    \item \textbf{Executable speculative backup construction.}
    We introduce a mechanism that reconstructs and preserves
    an independently testable core from the same generation
    response as a composite proposal, without an additional
    code-generation call.

    \item \textbf{Continuation-aware search.}
    We develop a budget-aware selection strategy that combines
    immediate optimization utility with the incremental
    continuation value of prospective backups. Future validation
    opportunities can therefore influence the current choice of proposal.
    Retained backups can then compete with alternative search actions.

    \item \textbf{Theoretical and empirical analysis.}
    We characterize composite-search reachability, backup
    option value, and finite-budget decision loss. We also evaluate
    SKS's optimization performance and the contribution of backups
    on KernelBench.

\end{enumerate}

\section{Related Work}
\label{sec:related}

\subsection{Automated GPU Kernel Optimization}

TVM and AutoTVM combine tensor-program compilation with learned cost
models \citep{chen2018tvm,chen2018learning}. Ansor and MetaSchedule
explore scheduling combinations through hierarchical search and
probabilistic program abstractions
\citep{zheng2020ansor,shao2022metaschedule}. TASO searches equivalent
computation-graph substitutions, while Mirage explores transformations
across GPU execution levels \citep{jia2019taso,wu2025mirage}.
SKS complements these transformation-space approaches by preserving an
executable partial implementation from a composite generation response.

\subsection{LLM-driven GPU Kernel Search}

CUDA-L1 and CUDA Agent improve kernel generators using execution feedback
and reinforcement learning \citep{li2026cudal1,dai2026cudaagent}.
Inference-time approaches instead organize exploration and evaluation
\citep{jaber2026autokernel,poddar2026kernelopt}.
PEAK uses natural-language transformations \citep{tariq2025peak}.
KernelFoundry uses evolutionary search \citep{wiedemann2026kernelfoundry}.
KernelBand allocates search resources with hardware feedback
\citep{ran2026kernelband}. K-Search plans through evolving optimization
hypotheses \citep{cao2026ksearch}, and SpecGen coordinates speculative
generation with validation \citep{guo2026specgen}. SKS keeps the generator
frozen and scores proposals using both immediate utility and the future
opportunity supplied by a designated executable Backup.

\subsection{Candidate Preservation and Budget-aware Search}

K-Search preserves optimization hypotheses, PEAK checkpoints contexts,
and KernelFoundry retains diverse implementations
\citep{cao2026ksearch,tariq2025peak,wiedemann2026kernelfoundry}.
KernelEvolve organizes search states in a graph, KernelAgent retains
high-performing candidates, and MKEvolve independently verifies and
recombines subkernels \citep{liao2026kernelevolve,cheng2026kernelagent,
yoo2026mkevolve}. KernelBand, KernelBrain, and SpecGen allocate resources
across search strategies or candidate evaluation
\citep{ran2026kernelband,che2026kernelbrain,guo2026specgen}.
In designated-core mode, SKS can retain at most one independently
testable subset from the response that supplies Main. Its prospective
value affects proposal selection. Once admitted, the Backup competes
with all available actions for a validation slot.

\section{Method}
\label{sec:method}

\begin{figure*}[tp]
    \centering
    \includegraphics[width=\textwidth]{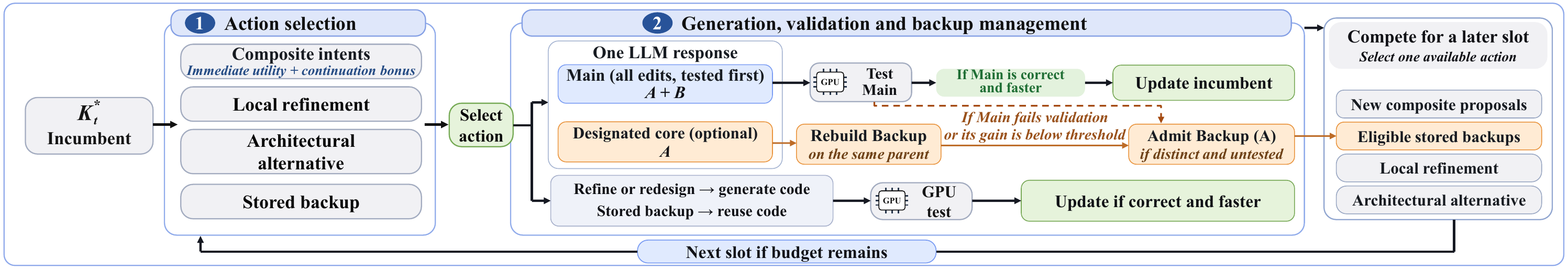}
    \caption{SKS search loop. In the example shown, one response supplies
    the composite edits ($A+B$) and designates $A$ as the core. SKS tests Main in
    the current slot. The solid orange arrow carries the Backup reconstructed
    on the same parent. The dashed arrow supplies Main's test result for
    admission. A correct speedup below the threshold can both update the
    incumbent and admit a distinct, untested Backup. The Backup is tested
    only if it wins a later slot.}
    \label{fig:sks-backup}
\end{figure*}

Figure~\ref{fig:sks-backup} shows how SKS separates proposal selection
from subsequent backup evaluation. Before generation, a composite can
receive credit for the chance to test its Backup later. After Main is tested, a retained Backup must win a new comparison
to obtain a validation slot. Retention therefore preserves an executable
alternative without committing the remaining budget to it.
The generator supplies the core designation, while the controller makes
the scheduling decisions. A Backup is neither assumed to improve its
parent nor tested automatically. Its role is to preserve a concrete
implementation that can be evaluated without another generation response.

\subsection{Search State and Candidate Proposals}
\label{sec:search-state}

A task supplies a correct reference kernel $K_0$, an input--output
contract, a correctness checker, and a target GPU. At round $t$, the state
is $s_t=(K_t^\star,H_t,\mathcal O_t,b_t)$: the fastest verified kernel,
execution histories, constructed but untested backups, and remaining
candidate slots. The reference $K_0$ defines final speedup; the pre-test
incumbent $K_t^\star$ defines the gain of the next candidate.
One selected action consumes
the current slot, and its execution feedback informs the next proposal
menu. An unsuccessful generation or validation still consumes its slot,
so failed attempts cannot expand the nominal search budget.

Let $K_t$ be the round-$t$ candidate and $T(K)$ the measured kernel latency. A correct candidate has log-gain
$r_t=\log(T(K_t^\star)/T(K_t))$. Invalid, incorrect, or duplicate
candidates record zero gain. Only correct improvements replace the
incumbent, so its log-speedup increases by $[r_t]_+$, where
$[x]_+=\max(x,0)$.

For a policy $\pi$, let $\E_\pi$ denote expectation over its search
trajectories. Our objective over $B$ slots is
\begin{equation}
\label{eq:sks-search-objective}
\max_\pi\;\E_\pi\!\left[\log\frac{T(K_0)}{T(K_{B+1}^\star)}\right]
=\max_\pi\;\E_\pi\!\left[\sum_{t=1}^{B}[r_t]_+\right].
\end{equation}

Given the incumbent, parent code, and execution feedback, a frozen LLM
proposes two composite intents, one local refinement, and one
architectural alternative, forming $\mathcal P_t$. A local refinement
seeks a targeted improvement within the current design. An architectural
alternative explores a different implementation structure. A composite
intent proposes a combination of transformations and specifies whether
to enable designated-core backup construction. The
controller ranks $\mathcal P_t$ together with stored backups in
$\mathcal O_t$, yielding four action categories. Code is generated only
for the selected new intent; a selected stored backup reuses existing code.

The two composite intents offer alternative optimization directions within
the same round. Their inclusion in the proposal menu does not mean that
both implementations are generated or tested.

\subsection{Constructing an Executable Backup}
\label{sec:backup-construction}

For a selected composite, a single generation response supplies the full
edit set $\mathcal E_t=\{e_1,\ldots,e_m\}$. When designated-core mode is
enabled, the same response tags each edit as \texttt{core} or
\texttt{extra}, defining
$\mathcal C_t=\{e_i\in\mathcal E_t:\operatorname{tag}(e_i)=\texttt{core}\}$.
The core may contain several edits, but it is one generator-designated
subset. The complete rewrite produces Main:
\begin{equation}
\label{eq:sks-main-construction}
K_t^{\mathrm{main}}=\operatorname{Apply}(K_t^\star,\mathcal E_t).
\end{equation}
Here $\operatorname{Apply}$ replays the specified edits on the parent kernel.
If the designated core is nonempty and can be reconstructed, SKS builds
at most one Backup:
\begin{equation}
\label{eq:sks-backup-construction}
K_t^{\mathrm{backup}}=\operatorname{Apply}(K_t^\star,\mathcal C_t).
\end{equation}
Both replays start from the same pre-test parent. Reconstructing Backup
independently prevents omitted \texttt{extra} edits from carrying over
from the completed Main. This procedure avoids listing all edit subsets. It also avoids a separate model call to regenerate the core.

The schematic in Figure~\ref{fig:sks-backup} uses the edit types from
Figure~\ref{fig:sks-motivation}(c). Let $A$ change the spatial tile size
and $B$ change the warp count. In this example, the generator tags $A$
as \texttt{core} and $B$ as \texttt{extra}. Main applies both edits to
the parent, while Backup applies only $A$ to the same parent. The two
edits belong to one composite proposal. A designated core can also
contain several mutually dependent edits. Main's outcome alone does
not identify their individual performance contributions.

The controller checks edit labels, source ranges, overlap, replay
consistency, and Python syntax before retaining Backup. These checks show whether the core can be rebuilt from source.
Execution tests then determine correctness and performance. If the core is missing or reconstruction fails, SKS keeps no Backup. It can still test Main if the full rewrite builds independently. Appendix~\ref{app:sks-cores}
details the checks and gives a tiling example.

\subsection{Validating Main and Managing the Backup Pool}
\label{sec:backup-management}

Main consumes the current validation slot. SKS compiles it, checks its
outputs, and times it on the target GPU. Any correct speedup updates the
incumbent. Backup admission uses a separate threshold
$\delta=\log(1.01)$, measured against the pre-test incumbent. If Main fails validation or yields $r_t<\delta$, a reconstructed, distinct Backup becomes eligible for $\mathcal O_t$. Thus, a correct Main with
$0<r_t<\delta$ both improves the incumbent and permits backup admission.
A Main reaching the threshold completes the composite action without
admitting its Backup.

The admission threshold measures incremental improvement over the
incumbent, separately from the experimental $1.05\times$ target over
PyTorch eager. Main may miss the local threshold despite meeting the
benchmark target, or improve the incumbent without reaching that target.
Backup admission thus reflects the current proposal's outcome rather
than absolute task coverage.

Admission follows duplicate detection and leaves all action categories
eligible for subsequent slots. A stored Backup is removed from the pool
when selected and evaluated with the same checker and timer. Its gain is
measured against the incumbent at that later round, which may have
improved since construction. Reusing source saves a code-generation call,
but every selected Backup consumes a full candidate slot. Implementation
details and construction statistics appear in
Appendices~\ref{app:sks-cores} and~\ref{app:sks-construction-stats}.

The construction parent and evaluation baseline have different roles.
The saved Backup is a standalone implementation of the original task;
its old edit script is not applied to a newer incumbent. It can therefore
remain available across several rounds without undoing intervening
improvements. Only a successful, faster execution changes the incumbent.

\subsection{Estimating Action Values from Execution Feedback}
\label{sec:action-value-estimation}

For a new action $a$, the model predicts the probability $p_a$ of reaching
$r\geq\delta$ and a relative speedup gain $g_a$ conditional on that event.
SKS uses $u_a=p_a\log(1+g_a)$ as a threshold-based utility prior. The
empirical reward is the full positive log-gain $[r]_+$, including gains
below $\delta$. SKS therefore uses $u_a$ as an initial estimate. It can differ from the expected reward. For a possible Backup (superscript $b$), both predictions assume a primary miss and a later backup test. Here $p_a^b$ predicts the probability of reaching $r\geq\delta$. The value $g_a^b$ predicts the relative gain given success. Its prior is
$u_a^b=p_a^b\log(1+g_a^b)$. Appendix~\ref{app:sks-calibration} gives
the statistical interpretation of these priors.

\begingroup
\setlength{\abovedisplayskip}{5pt}
\setlength{\belowdisplayskip}{5pt}
\setlength{\jot}{2pt}
Let $H_a$ contain measured log-gains in the action family and $H_a^b$
contain those of tested backups. The two composite intents share a
history; refinement and architecture have separate histories. An
untested Backup contributes no observation, even when its Main fails.
For a multiset $Y$ of $|Y|$ observations,
$M(u,Y)=(2u+\sum_{y\in Y}y)/(2+|Y|)$ gives prior $u$
the weight of two observations. SKS computes
\begin{equation}
\label{eq:sks-history-estimates}
\begin{aligned}
\widehat p_a&=M\bigl(p_a,\{\Ind[r\geq\delta]\}_{r\in H_a}\bigr),\\
I_a&=M\bigl(u_a,\{[r]_+\}_{r\in H_a}\bigr),\\
V_a&=M\bigl(u_a^b,\{[r]_+\}_{r\in H_a^b}\bigr).
\end{aligned}
\end{equation}
\endgroup
Here $\Ind[\cdot]$ equals one when its condition holds and zero otherwise.
The estimate $\widehat p_a$ measures threshold success, while $I_a$ and
$V_a$ estimate positive log-gain for ranking candidates. Thus, correct gains
below $\delta$ contribute to utility but not threshold success; invalid and
incorrect candidates contribute zero to both. Pooling across search states
yields prior weight $2/(n+2)$ after $n$ observations.

\subsection{Budget-Aware Action Selection}
\label{sec:budget-aware-selection}

For a prospective Backup, the direct-action reference is
$D_t=\max\{I_{\mathrm{refine}},I_{\mathrm{architecture}}\}$.
These terms estimate the immediate utilities of refinement and architecture.
The margin $[V_a-D_t]_+$ measures its estimated advantage over spending
a later slot on one of these direct actions. This advantage is realized
only after a primary miss and with sufficient budget. Let $J_t(a)$ be
one when designated-core mode is enabled and $b_t\geq2$, and zero
otherwise. The new composite receives the score
\begin{equation}
\label{eq:sks-action-score}
\boxed{S_t(a)=I_a+J_t(a)(1-\widehat p_a)[V_a-D_t]_+}\,.
\end{equation}
The first slot evaluates Main; a second makes a later Backup test
possible. With one slot remaining, the continuation bonus vanishes.
SKS makes this estimate before code generation. The source checks then determine whether SKS can keep the designated Backup.

$D_t$ is a restricted reference over refinement and architecture. It
avoids recursively inserting other composites' continuation scores into
the same estimate, but can understate competition from stored backups
or future proposals. Actual slot allocation compares all available
actions. At each round, SKS maximizes $W_t(a)$ over
$\mathcal P_t\cup\mathcal O_t$, where
\begin{equation}
\label{eq:sks-slot-choice}
W_t(a)=\begin{cases}
S_t(a) & \text{new composite},\\
I_a & \text{refinement or architecture},\\
V_a & \text{stored Backup}.
\end{cases}
\end{equation}
A stored Backup receives no primary-miss discount, since that event has
already occurred. Its prospective value can help the original composite
win a slot, but the retained implementation must win a fresh comparison
to be tested. The example below illustrates the budget dependence;
Algorithm~\ref{alg:sks} summarizes the loop.

The earlier continuation bonus is not reserved credit for the resulting
Backup. After a miss, its source is a separate candidate whose value must
be compared with the current menu and updated execution histories. Other
actions can improve the incumbent before the Backup is selected, reducing
the gain it eventually realizes. Thus, the score assigns value to an
available future choice while leaving the controller free to test a stronger candidate when that slot becomes available.

\paragraph{Illustrative budget-aware decision.}
\label{sec:sks-budget-example}

Consider a new composite with $I_a=0.020$, $\widehat p_a=0.40$,
$V_a=0.050$, and $D_t=0.030$, where utilities are positive log-gains.
With designated-core mode enabled and two slots remaining,
\eqref{eq:sks-action-score} gives
$S_t(a)=0.020+(1-0.40)(0.050-0.030)=0.032$.
The prospective Backup can therefore make the composite preferable to
the direct action despite its lower immediate utility. With one slot,
$J_t(a)=0$ and the score is $0.020$, below the direct reference.

\begin{algorithm}[tb]
\caption{Speculative Kernel Search}
\label{alg:sks}
\begin{algorithmic}[1]
\REQUIRE Reference $K_0$, frozen LLM, candidate budget $B$
\STATE Initialize $K^\star\gets K_0$, $H\gets\varnothing$, $\mathcal O\gets\varnothing$.
\FOR{$t=1,\ldots,B$}
    \STATE Propose two composites, one refinement, and one architecture.
    \STATE Estimate values by \eqref{eq:sks-history-estimates} and score composites by \eqref{eq:sks-action-score}.
    \STATE Select the highest-scoring action by \eqref{eq:sks-slot-choice}.
    \IF{a stored Backup is selected}
        \STATE Retrieve its source and remove it from $\mathcal O$.
    \ELSE
        \STATE Generate the selected implementation.
        \IF{composite with designated-core mode}
            \STATE Replay its designated core on the same parent; retain Backup if source checks pass.
        \ENDIF
    \ENDIF
    \STATE Validate the candidate, time it if correct, and record its gain relative to the pre-test incumbent.
    \STATE Update $K^\star$ if the candidate is correct and faster.
    \IF{Main was tested and either failed validation or yielded $r_t<\delta$}
        \STATE Enqueue its Backup if reconstructed and distinct.
    \ENDIF
\ENDFOR
\STATE \textbf{return} $K^\star$.
\end{algorithmic}
\end{algorithm}

\section{Theoretical Analysis}
\label{sec:theory}

\paragraph{Composite reachability.}
A strictly improving single-edit search misses an edit set if every
legal single-edit path to it contains a non-improving step.
A composite can test the set directly (Appendix~\ref{app:sks-reachability}).
Its score must also account for what the search can test after Main.

\paragraph{Value of a Backup before generation.}
Consider a composite proposal $a$ in state $s$ with two validation
slots left. After testing Main, the controller observes a state $Z$
that includes the updated incumbent and the final candidate menu.
Let $E_a$ denote admission of the new Backup after a primary miss,
successful reconstruction, and duplicate checks. On $E_a$, let
$V_B(Z)$ be its conditional expected positive log-gain over the updated
incumbent. Let $D_{\rm all}(Z)$ be the highest such expectation among
all other available actions. Holding the observed state and those
actions fixed, access to the Backup adds
\begin{equation}
\label{eq:sks-option-main}
\Omega(s,a)=\E\!\left[\Ind[E_a]\,[V_B(Z)-D_{\rm all}(Z)]_+
                      \mid s,a\right].
\end{equation}
The integrand is zero off $E_a$. The two conditional utilities may have equal means across admitted cases.
Even then, the option has positive value if each choice is better in some
observable states of positive probability. For example, suppose the Backup's advantage is $0.04$
in half of the admitted cases and $-0.04$ in the rest. Testing it
only in the former adds $0.02$ in expected log-gain per admission
(Appendix~\ref{app:sks-option}).

\paragraph{Connection to the proposal score.}
The two-slot value adds Main's expected gain $\bar I_a$, the expected
value of the remaining menu $\E[D_{\rm all}(Z)\mid s,a]$, and $\Omega(s,a)$.
Suppose the menu baseline is a common constant $\bar D_t$,
every enabled miss admits a Backup, and its conditional utility on
admission is constant at $\bar V_a$. Let $\bar p_a$ be the true probability that Main reaches the threshold. Subtracting the common baseline gives
\begin{equation}
\label{eq:sks-two-stage-theory}
Q_t(a)=\bar I_a+J_t(a)(1-\bar p_a)[\bar V_a-\bar D_t]_+.
\end{equation}
SKS estimates these terms before generation. For example, a new Backup
may beat refinement and architecture but still lose the final slot to
a stronger stored Backup. Equation~\eqref{eq:sks-action-score} can then
overstate its advantage. If initial proposals lead to different expected
menus, their baseline values also matter for ranking them.
Appendices~\ref{app:sks-two-stage} and~\ref{app:sks-decision-error}
give the reduction and the local decision-loss bound under bounded score errors.

\section{Experiments}
\label{sec:experiments}

We evaluate Speculative Kernel Search (SKS) on KernelBench
under a fixed candidate budget.
Our experiments investigate three questions:
(1) whether SKS achieves effective kernel optimization across
different operator complexities;
(2) whether executable backups provide additional optimization
opportunities; and
(3) how continuation-aware selection changes action preferences
and the allocation of candidate slots.

\begin{table*}[t]
\centering
\small
\setlength{\tabcolsep}{6pt}
\caption{
KernelBench results on 59 common tasks with at most
20 candidate slots per task.
GM denotes geometric mean speedup over PyTorch eager,
and Fast$_{1.05}$ denotes the number of tasks achieving
at least $1.05\times$ speedup.
}
\label{tab:overall}
\begin{tabular}{lcccccc}
\hline
& \multicolumn{2}{c}{Overall (59)}
& \multicolumn{2}{c}{Level 1 (30)}
& \multicolumn{2}{c}{Level 2 (29)}\\
\cline{2-7}
Method
& GM & Fast$_{1.05}$
& GM & Fast$_{1.05}$
& GM & Fast$_{1.05}$\\
\hline
\textbf{SKS (Ours)}
& $\mathbf{2.196}$
& $\mathbf{37/59}$
& $\mathbf{1.669}$
& $\mathbf{16/30}$
& $2.916$
& $\mathbf{21/29}$\\

Greedy Search
& $2.136$
& $29/59$
& $1.484$
& $14/30$
& $\mathbf{3.113}$
& $15/29$\\

GEPA~\citep{agrawal2026gepa}
& $2.133$
& $24/59$
& $1.551$
& $11/30$
& $2.966$
& $13/29$\\

K-Search~\citep{cao2026ksearch}
& $2.009$
& $29/59$
& $1.530$
& $13/30$
& $2.665$
& $16/29$\\

EvoX~\citep{liu2026evox}
& $2.000$
& $25/59$
& $1.441$
& $12/30$
& $2.806$
& $13/29$\\

KernelFoundry~\citep{wiedemann2026kernelfoundry}
& $1.871$
& $21/59$
& $1.380$
& $9/30$
& $2.564$
& $12/29$\\

KernelBand~\citep{ran2026kernelband}
& $1.811$
& $25/59$
& $1.475$
& $12/30$
& $2.240$
& $13/29$\\
\hline
\end{tabular}
\end{table*}

\subsection{Experimental Setup}
\label{sec:exp_setup}

\paragraph{Tasks and execution environment.}
We evaluate 59 of the 60 initially selected KernelBench tasks
\citep{ouyang2025kernelbench} for which all methods have complete results.
These include 30 Level~1 and 29 Level~2 tasks. All methods start from the same reference
implementations and use gpt-6-luna with the high reasoning configuration
on an NVIDIA RTX 4090. Task interfaces, correctness checks, and hardware
measurement protocols are shared across methods.

\paragraph{Compared methods.}
We compare SKS with representative search methods
from different families.
Greedy Search serves as a basic iterative optimization
baseline.
GEPA uses feedback-driven prompt evolution
\citep{agrawal2026gepa}.
K-Search performs multi-step optimization planning
\citep{cao2026ksearch}.
EvoX evolves both candidate solutions and their
search strategies \citep{liu2026evox}.
KernelFoundry employs quality-diversity evolutionary
search for GPU kernel optimization
\citep{wiedemann2026kernelfoundry}.
KernelBand allocates optimization resources
using hardware-aware multi-armed bandits
\citep{ran2026kernelband}.
These methods provide complementary comparisons
for evaluating the search performance of SKS.

\paragraph{Search budget.}
Each method is allocated at most 20 candidate slots
per task, with early stopping permitted.
Each selected action consumes one slot, including failed generation
attempts, incorrect implementations, and duplicates.
Evaluating a stored Backup reuses its saved source and consumes one slot.
Planning and reflection calls are accounted for separately.
This protocol limits the number of candidates each method can try.
Total computational costs can still differ. Calls can produce responses of different lengths. The cost of compiling,
checking, and timing a candidate can also vary. Accordingly, the comparisons below characterize optimization
under a common candidate-count budget.

\paragraph{Evaluation metrics.}
For task $i$, the speedup over PyTorch eager is
\begin{equation}
    s_i =
    \frac{T_i^{\mathrm{eager}}}
         {T_i^{\mathrm{best}}},
\end{equation}
where $T_i^{\mathrm{eager}}$ is the PyTorch eager latency and
$T_i^{\mathrm{best}}$ is the lowest latency among the correct kernels found within the search
budget for task $i$.
We report the geometric mean speedup:
\begin{equation}
    \mathrm{GM}(\mathcal{D})
    =
    \exp\left(
    \frac{1}{|\mathcal{D}|}
    \sum_{i\in\mathcal{D}}\log s_i
    \right),
\end{equation}
where $\mathcal{D}$ denotes the evaluated task set.
We additionally report the number of tasks achieving
at least $1.05\times$ speedup over PyTorch eager,
denoted by $\mathrm{Fast}_{1.05}$.
Results are reported separately for the complete
59-task set and its Level~1 and Level~2 subsets.

\subsection{Overall Comparison with Existing Methods}
\label{sec:overall}

We first compare SKS with the existing search methods
under the same candidate budget.
Table~\ref{tab:overall} reports the geometric mean
speedup and the number of tasks reaching the
$1.05\times$ threshold across the complete benchmark
and the two task levels.

\paragraph{Performance across all tasks.}
SKS achieves the highest geometric mean speedup
of $2.196\times$ across the 59 tasks.
It also enables 37 tasks to reach at least
$1.05\times$ speedup, corresponding to 62.7\%
of the evaluated tasks.
Among the compared methods, Greedy Search has
the next highest geometric mean at $2.136\times$.
Greedy Search and K-Search each reach
the target on 29 tasks.
Thus, SKS improves the geometric mean speedup
and increases the number of tasks reaching the
target by eight compared with the strongest
competing coverage results.

\paragraph{Results on Level 1.}
The advantage of SKS is particularly evident
on individual-operator tasks.
SKS achieves a geometric mean speedup of
$1.669\times$, exceeding the next highest result
of $1.551\times$ from GEPA.
It also reaches the $1.05\times$ threshold on
16 of 30 tasks, more than any other evaluated
method.
These results indicate that SKS can effectively
exploit its search opportunities even when
optimizing individual operators.

\paragraph{Results on Level 2.}
On fused-operator tasks, SKS reaches the
$1.05\times$ threshold on 21 of 29 tasks,
the highest count among the evaluated methods.
This exceeds the next highest count of 16
achieved by K-Search.
The result indicates that SKS can find useful
implementations across a broad range of fused
operator patterns, where multiple program
transformations may interact.

Greedy Search leads on Level~2 geometric mean speedup
($3.113\times$ versus $2.916\times$ for SKS). On the same 29 tasks,
SKS reaches the $1.05\times$ target on 21, compared with 15 for Greedy
Search. The geometric mean weights each task's log-speedup equally.
Threshold coverage counts each qualifying task once, regardless of how
far its speedup exceeds the target. The two metrics consequently favor
different methods on this subset.

Overall, SKS achieves the highest geometric mean
speedup across the complete benchmark, the best
results on Level~1, and the largest number of
tasks reaching the target speedup in both levels.
These results demonstrate the effectiveness of
the proposed search mechanism across different
kernel optimization settings.

\subsection{Search Action Distribution}
\label{sec:action_distribution}

Table~\ref{tab:action_distribution} reports the controller's choices across
all 1,180 candidate slots. Composite proposals account for 60.5\% of slots,
local refinement and architectural exploration together account for 28.2\%,
and stored backups receive 11.3\%. These labels describe controller actions.
Figure~\ref{fig:sks-motivation}(a) measures source-level edit granularity
for seven baseline methods, including Best-of-$N$.
Table~\ref{tab:overall} compares SKS with the other six on task performance.
Construction outcomes for the 714 composite actions
are reported in Appendix~\ref{app:sks-construction-stats}.

\begin{table}[t]
\centering
\small
\caption{Selected search actions across 1,180 candidate slots on the
59-task benchmark.}
\label{tab:action_distribution}
\begin{tabular}{lrr}
\hline
Action & Count & Share\\
\hline
Composite proposal & 714 & 60.5\%\\
Local refinement & 191 & 16.2\%\\
Architectural exploration & 142 & 12.0\%\\
Stored backup & 133 & 11.3\%\\
\hline
Total & 1,180 & 100.0\%\\
\hline
\end{tabular}
\end{table}

\subsection{Effectiveness of Executable Backups}
\label{sec:backup}

A central component of SKS is preserving an
independently executable core from a composite
proposal.
We analyze the actual execution outcomes of
retained backups to determine whether they
provide useful optimization opportunities.

\paragraph{Backup validation outcomes.}
Across the 59 tasks, SKS evaluates 133 retained
backups.
Among them, 75 pass correctness verification,
corresponding to a correctness rate of $56.4\%$.
More importantly, 11 backups improve the incumbent
and establish a new best runtime for their
respective tasks.

\begin{table}[t]
\centering
\small
\caption{
Correctness and optimization outcomes of evaluated
backups across 59 KernelBench tasks.
}
\label{tab:backup}
\begin{tabular}{lc}
\hline
Metric & Result\\
\hline
Evaluated backups & 133\\
Backups passing correctness checks & 75 (56.4\%)\\
Backups improving the incumbent & 11 (8.3\%)\\
Improvements among correct backups & 11/75 (14.7\%)\\
\hline
\end{tabular}
\end{table}

These results demonstrate that backups are not
merely alternative representations of the primary
implementation.
Some retained implementations can independently
pass verification and improve the best-known
implementation.
Importantly, these improvements are obtained
without requesting another code-generation response
for the same core implementation.
Correctness and incumbent improvement measure different outcomes:
a correct Backup may still be slower than the incumbent at its evaluation
round. These rates describe the 133 backups that SKS selected for testing
after construction and admission. They do not give the recovery rate for
all composite misses. Appendix~\ref{app:sks-construction-stats} reports the
earlier construction stage separately. The eleven improvements are
evaluation events, whereas the first-target analysis below counts tasks.

\paragraph{Contribution to reaching the target.}
We further trace the candidate type responsible
for first reaching the $1.05\times$ speedup threshold.
Among the 37 tasks reaching this threshold,
23 first achieve it through a composite primary,
four through a retained backup, and the remaining
ten through local refinement or architectural
exploration.

\begin{table}[t]
\centering
\small
\caption{
First candidate type reaching the $1.05\times$
speedup threshold among the 37 successful tasks.
}
\label{tab:backup_target}
\begin{tabular}{lc}
\hline
Candidate type & Tasks\\
\hline
Composite primary & 23\\
Executable backup & 4\\
Local refinement or architectural exploration & 10\\
\hline
Total & 37\\
\hline
\end{tabular}
\end{table}

Notably, four tasks first reach the target through
a retained backup.
This provides direct evidence that preserving
a partial implementation can create successful
optimization paths beyond those realized by
the initially evaluated composite candidates.

\subsection{Influence of Continuation-aware Selection}
\label{sec:continuation}

We replay recorded decision menus after removing the continuation bonus,
holding the available actions, execution histories, and other scores fixed.
This comparison isolates the bonus's influence on action ranking. Of
the 1,180 selected actions in Table~\ref{tab:action_distribution}, 1,176
have complete decision-state records. Removing the bonus changes the
highest-ranked action in 52 records, distributed across 20 tasks. A composite
can receive a positive bonus even when the same action ranks first in
both versions of the recorded menu.

These results show that prospective Backup value changes proposal
preferences before generation, in addition to guiding later backup
evaluation. The comparison measures sensitivity at the recorded states. It does
not estimate the end-to-end performance difference between search policies,
because their later states and candidate menus can differ. The case
study below traces how a continuation-sensitive decision and a deferred
Backup evaluation occur within one observed trajectory.

\subsection{Case Study: A Deferred Backup Becomes the Best Implementation}
\label{sec:case_study}

KernelBench Level~2 Task~19 combines transposed convolution, GELU,
and GroupNorm. Table~\ref{tab:case_study} shows how an executable core
survives a primary miss and is evaluated later.

\begin{table}[t]
\centering
\small
\caption{Selected steps of the Task~19 trajectory.}
\label{tab:case_study}
\begin{tabular}{@{}clp{0.60\columnwidth}@{}}
\toprule
Attempt & Action & Execution outcome\\
\midrule
1 & Main & Numerical validation fails; Backup retained.\\
2 & Backup & Correct; latency decreases from 33.12 to 28.41 ms.\\
17 & Main & 28.48 ms versus the 28.32 ms incumbent.\\
20 & Backup & 28.27 ms; final best implementation.\\
\bottomrule
\end{tabular}
\par\smallskip
\begin{tabular}{@{}lrrr@{}}
\toprule
\multicolumn{4}{c}{Action scores at attempt 17}\\
Action & Immediate & Backup bonus & Total\\
\midrule
Architecture & 0.00571 & 0 & 0.00571\\
Composite & 0.00247 & 0.01151 & \textbf{0.01398}\\
\bottomrule
\end{tabular}
\end{table}

At attempt 17, architecture has immediate score $0.00571$, above the
composite's $0.00247$. The composite's backup bonus of $0.01151$ raises
its final score to $0.01398$, making it the preferred action. Main does
not improve the incumbent, but its retained Backup is selected at
attempt 20 and becomes the final winner. Two final measurements give
28.27 and 28.25 ms, approximately $1.15\times$ faster than same-GPU
PyTorch eager. This trajectory connects the prospective scoring decision
with a later useful evaluation of the preserved implementation.

The two backup evaluations illustrate different stages of the same
mechanism. At attempt 2, a correct core survives a numerical failure in
the full proposal. At attempt 20, the retained implementation improves
on an incumbent that was already faster than its earlier parent. In
both cases, source preservation makes the partial rewrite available,
while a later selection decision determines when to spend its validation
slot. The trace documents these observed choices and outcomes rather
than the result of an unexecuted alternative policy.

\section{Limitations and Future Work}
\label{sec:limitations}

SKS makes deliberate design choices to balance exploration
opportunities and evaluation costs under a finite budget.
Backup construction currently focuses on composite proposals,
where feedback on the full proposal may hide the value of individual edit
subsets. Local refinement and architectural alternatives remain direct search
actions to avoid extra decomposition and validation costs. SKS also retains at most
one generator-designated core per composite response. This avoids
trying every subset and incurring additional generation costs.
Future work could extend backup construction based on which subsets can be rebuilt and their potential value. It could also
study when to keep multiple promising cores and incorporate
operator characteristics, hardware behavior, and search states
into continuation-value estimation. Extending the current
short-horizon decision mechanism to longer-horizon budget
allocation is another promising direction.

\section{Conclusion}
\label{sec:conclusion}

SKS preserves a generator-designated executable core from the same
response as a composite rewrite and lets its prospective value influence
budget-aware action selection. Main is tested first, while a retained
Backup competes for later validation alongside new proposals. Our analysis
characterizes composite reachability, deferred option value, and local
decision loss under explicit estimation assumptions. On KernelBench,
SKS achieves the strongest aggregate speedup and target coverage among
the evaluated methods. Tests of stored backups confirm additional
improvements. Generation and GPU evaluation costs can still vary across
methods under the shared candidate-slot limit. Decision replay shows that
continuation credit changes
proposal preferences. The case study traces a deferred evaluation
that leads to a useful improvement. These findings support executable backup preservation and
continuation-aware scheduling as practical components of finite-budget
kernel search.

\flushcolsend
\clearpage
\raggedcolsend
\appendix
\numberwithin{equation}{section}
\section{SKS Implementation Details}
\label{app:sks-details}

For each task, candidate implementations share the input--output contract,
correctness checker, and target GPU. Each selected action consumes one slot,
including a failed generation, duplicate, incorrect implementation, or stored
Backup evaluation. We track code-generation calls, validations, and API costs
separately.

\subsection{Validation and Execution History}
\label{app:sks-state}
\label{app:sks-calibration}

The state $s_t=(K_t^\star,H_t,\mathcal O_t,b_t)$ records the
incumbent, action histories, untested backups, and remaining slots.
Among previously verified candidates $\mathcal V_t$, the incumbent is
$K_t^\star=\arg\min_{K\in\mathcal V_t}T(K)$.

For a correct candidate, log-gain is measured against the incumbent
immediately before evaluation. Invalid, incorrect, or duplicate candidates
record zero gain. The positive reward $[r]_+$ updates the utility history,
whereas $\Ind[r\geq\delta]$ updates threshold success. In particular,
$0<r<\delta$ improves the incumbent while leaving the Backup eligible
for admission. Only tested backups contribute to $H_a^b$; neither an
untested source nor its Main's failure is a measured backup outcome.

\paragraph{Utility priors and threshold events.}
The threshold event and the utility target enter separate history
updates in \eqref{eq:sks-history-estimates}. For a candidate's outcome
distribution, the expected positive log-gain satisfies
\begin{equation}
\label{eq:sks-reward-decomposition}
\begin{aligned}
\E[[r]_+] &= \Pr(r\geq\delta)\E[r\mid r\geq\delta]\\
          &\quad + \E[r\Ind(0<r<\delta)].
\end{aligned}
\end{equation}
The product $p_a\log(1+g_a)$ is a threshold-based plug-in prior for this
utility. It does not explicitly predict the second term. Also, the
logarithm of a predicted relative gain need not equal the conditional
expected log-gain in the first term. The prior is thus an initialization
for ranking, rather than an identity for the expected reward. Calibration
uses all observed positive gains, including subthreshold improvements.
The backup prior is treated in the same manner using tested-backup history.

For $n$ observations with empirical mean $\bar y$, the update can be
written $M(u,Y)=\frac{2}{n+2}u+\frac{n}{n+2}\bar y$.
The model prior has the weight of two observations and is the entire
estimate when $n=0$. Its direct contribution decreases as the history
grows. Pooling by action family shares evidence among related proposals.
This does not require the gain distribution to stay the same across incumbents
or guarantee a uniform
prediction-error bound for every candidate. The theoretical decision
bound applies when this error bound holds.

\begin{table*}[tp]
\centering
\caption{Construction outcomes for the 714 selected composite actions.
Saving source does not establish execution correctness or guarantee
later evaluation.}
\label{tab:backup_construction}
\begin{tabular}{lrrr}
\toprule
Mode & Actions & Source saved & Source not saved\\
\midrule
Designated core (\texttt{drop\_extra}) & 464 & 386 & 78\\
No backup mode & 249 & 0 & 249\\
Ancestor replay & 1 & 0 & 1\\
\midrule
Total & 714 & 386 & 328\\
\bottomrule
\end{tabular}
\end{table*}

\subsection{Designated-Core Replay and Duplicate Detection}
\label{app:sks-cores}

In designated-core mode, each edit in the selected composite response
has a \texttt{core} or \texttt{extra} label. The \texttt{core}-tagged edits
jointly define the single subset $\mathcal C_t$. The controller retains
the original parent source and uses it for both the full replay and the
independent core replay in \eqref{eq:sks-main-construction} and
\eqref{eq:sks-backup-construction}.

The source-level checks validate labels and referenced ranges, reject
overlapping edits, check replay in the specified order on the parent,
and parse the resulting Python source. An absent or empty designated
core yields no Backup. If core reconstruction fails but the full rewrite
can still be built on its own, Main can proceed alone. A malformed full
edit script can also prevent Main construction. A candidate that passes these source checks
can proceed to validation. The execution pipeline then checks runtime
dependencies and semantic correctness and measures speed.

For example, let $e_1$ introduce a tiled loop, $e_2$ adapt its launch
configuration, and $e_3$ unroll the loop. If $e_1$ and $e_2$ are tagged
\texttt{core} and $e_3$ is tagged \texttt{extra}, Main applies all three
edits and Backup applies $\{e_1,e_2\}$ to the original parent. Replaying
the core preserves the tiled loop and its launch change without carrying
over unrolling. Retaining only $e_1$ could omit the required launch
change; retaining only $e_3$ could refer to a loop absent from the parent.
Such dependencies motivate independent reconstruction and subsequent
execution-based validation.

When Main misses its threshold, the controller compares normalized source
or abstract syntax trees to remove duplicates before admitting a
reconstructed Backup. A distinct source enters
$\mathcal O_{t+1}=\mathcal O_t\cup\{K_t^{\mathrm{backup}}\}$.
The stored implementation remains associated with its original
construction parent. When selected, it is removed from the pool and
its performance is compared with the incumbent at that later round.

\subsection{Backup Construction Statistics}
\label{app:sks-construction-stats}

Table~\ref{tab:backup_construction} separates requests for backup
construction from the availability of saved source. Among 714 selected composite actions, 464 used designated-core mode, recorded as
\texttt{drop\_extra}. Of these, 386 saved a Backup source and 78 did not.
Another 249 composite actions selected no backup mode. One ancestor-replay
attempt produced no saved Backup. These counts concern construction;
admission additionally depends on Main's outcome and duplicate detection,
and evaluation requires winning a later slot. The 133 tested backups in
Table~\ref{tab:backup} therefore represent a later stage of the search.

\section{Theoretical Statements and Proofs}
\label{app:sks-proofs}
\numberwithin{theorem}{section}
\numberwithin{corollary}{section}
\numberwithin{proposition}{section}
\numberwithin{definition}{section}
\numberwithin{assumption}{section}

The reachability claim concerns the edit sets a policy can evaluate.
The value analysis conditions on the actions available after Main, and
the decision-loss bound compares actions at states visited by the search.

\subsection{Reachability of a Composite Rewrite}
\label{app:sks-reachability}

Let $\mathcal E$ be a set of edits to $K_0$ and $K(S)$ the kernel obtained by
applying $S\subseteq\mathcal E$. For an executable, correct kernel, write
$F(S)=\log(T(K_0)/T(K(S)))$, with $F(\varnothing)=0$.

\begin{definition}[Strictly improving path]
A legal single-edit path adds one edit at a time, starting from
$S_0=\varnothing$ and ending at $S_n=S^\star$. It is strictly improving
if $F(S_j)>F(S_{j-1})$ at every step.
\end{definition}

\begin{theorem}[Composite reachability]
Suppose $F(S^\star)>0$ and every legal single-edit path from $\varnothing$
to $S^\star$ contains a step with $F(S_j)\leq F(S_{j-1})$. A search policy
that accepts only strictly improving single edits cannot reach $S^\star$
along any such path. A policy that can propose $S^\star$ in one rewrite
can evaluate it directly.
\end{theorem}

\begin{proof}
On every legal single-edit path, the policy must reject at least one
transition before reaching $S^\star$. A direct proposal applies the entire
edit set before measuring $F(S^\star)$, so its evaluation requires no
intermediate acceptance decision.
\end{proof}

\subsection{State-Dependent Backup Option Value}
\label{app:sks-option}

Fix a state $s$ with two validation slots and a first action $a$.
Compare two final-slot menus after the same realization of Main.
On the admission event $E_a$, one menu includes the newly constructed
Backup and the other omits only that action. Both give the controller
the same information $Z$ and the same rival actions. Each rival has the
same outcome distribution in both menus. Preserving the source consumes no validation slot.
We assume finite conditional expected utilities and a nonempty rival
menu (stopping with zero gain can be included).
For each rival, evaluate its positive log-gain in expectation given
$Z$, before observing the outcome of its test. Their maximum is
$D_{\rm all}(Z)$. Define $V_B(Z)$ analogously on $E_a$.

\begin{proposition}[Value of selective evaluation]
The expected increase in optimal final-slot utility from making the new
Backup available is \eqref{eq:sks-option-main}. Suppose admission has positive
probability. Compare deciding whether to use the Backup after observing $Z$
with fixing that choice on admission. The first rule is strictly better
exactly when the Backup has a strict advantage in some admitted states and
a strict disadvantage in others, each with positive conditional probability.
\end{proposition}

\begin{proof}
The two menus are identical outside $E_a$. On $E_a$ their optimal conditional
values are $\max\{V_B(Z),D_{\rm all}(Z)\}$ and $D_{\rm all}(Z)$.
Averaging their difference gives \eqref{eq:sks-option-main}.
Let $q=\Pr(E_a\mid s,a)>0$, let $\E_E$ condition on $s,a,E_a$, and
write $X=V_B(Z)-D_{\rm all}(Z)$. A fixed choice on admission either
always tests the Backup or always delegates the slot to the best rival
for the observed state. Its best increment is $q[\E_E X]_+$.
The additional gain from adapting the choice is
\[
q\big(\E_E[X_+]-[\E_E X]_+\big)
 = q\min\{\E_E[X_+],\,\E_E[(-X)_+]\}.
\]
The identity follows by writing $X=X_+-(-X)_+$. The minimum is positive
exactly when both signs occur with positive conditional probability.
For $q=0$, the two menus always coincide and the option value is zero.
\end{proof}

For example, take two equally likely admitted states with conditional
utilities $(V_B,D_{\rm all})$ of $(0.05,0.01)$ and $(0.01,0.05)$.
Both fixed choices yield $0.03$ on average. Choosing after observing
the state yields $0.05$, a gain of $0.02$ conditional on admission.
The numbers denote expectations available for the decision.

More generally, if preserving a Backup leaves existing actions, their
transitions, and the budget unchanged, the controller can follow any
previously feasible search path by skipping that Backup. Preservation
therefore weakly expands the reachable set of terminal kernels.

\subsection{Continuation Value in the Two-Stage Model}
\label{app:sks-two-stage}

Let $U_2(s,a)$ denote the expected sum of Main's positive log-gain
and the gain from choosing the final action with the highest conditional
expected utility. On each search path the two realized gains sum to
the terminal log-speedup relative to the incumbent at $s$. Conditioning on $Z$ gives
\begin{equation}
\label{eq:two-stage-value}
U_2(s,a)=\bar I_a+\E[D_{\rm all}(Z)\mid s,a]+\Omega(s,a).
\end{equation}
Here $\bar I_a$ is the true expected first-slot gain. The middle term
can depend on the proposal through the resulting incumbent, execution
history, or next menu.

\begin{proposition}[Common-baseline reduction]
Assume $D_{\rm all}(Z)=\bar D_t$ for every compared action and outcome.
With designated-core mode enabled, assume that every primary miss admits
the new Backup and that $V_B(Z)=\bar V_a$ on admission. Then ranking
first actions by \eqref{eq:sks-two-stage-theory} maximizes $U_2(s,a)$
under optimal final-slot selection in this model.
\end{proposition}

\begin{proof}
In the two-slot setting, the admission probability is
$J_t(a)(1-\bar p_a)$ under the assumptions. On admission the positive
advantage is $[\bar V_a-\bar D_t]_+$.
Substituting their product into \eqref{eq:two-stage-value} and
subtracting the same $\bar D_t$ for every proposal gives
\eqref{eq:sks-two-stage-theory}. An action with no new backup option
has zero increment. If only the current slot exists, its value reduces
to the immediate gain.
\end{proof}

For the full search problem, the optimal value instead satisfies
\begin{equation}
V^\star(s,b)=\max_{a\in\mathcal A(s)}
\E\!\left[R(s,a)+V^\star(s',b-1)\right],
\end{equation}
where $R(s,a)$ is immediate positive log-gain and $s'$ is the resulting
state. SKS uses a short-horizon approximation with estimated utilities
and the direct-action reference $D_t$. The two-stage theorem provides
the interpretation of that score under its stated assumptions.

\subsection{Per-Decision and Cumulative Estimation Error}
\label{app:sks-decision-error}

At a state the search visits in round $t$, let $W_t^\circ(a)$ be the exact reference
value of each available action and $W_t(a)$ its computed score. Let
$a_t^\circ\in\arg\max_a W_t^\circ(a)$ and
$a_t^\star\in\arg\max_a W_t(a)$, over the same available action set.

\begin{theorem}[One-step decision loss]
\label{thm:one-step-regret}
If $|W_t(a)-W_t^\circ(a)|\leq\epsilon_t$ for every available action, then
\begin{equation}
\label{eq:one-step-regret}
d_t=W_t^\circ(a_t^\circ)-W_t^\circ(a_t^\star)\leq2\epsilon_t.
\end{equation}
\end{theorem}

\begin{proof}
The uniform bound and optimality of $a_t^\star$ for the computed scores give
\[
\begin{aligned}
W_t^\circ(a_t^\circ)
&\leq W_t(a_t^\circ)+\epsilon_t\\
&\leq W_t(a_t^\star)+\epsilon_t\\
&\leq W_t^\circ(a_t^\star)+2\epsilon_t.
\end{aligned}
\]
Rearranging yields \eqref{eq:one-step-regret}.
\end{proof}

\begin{corollary}[Cumulative local decision loss]
If the per-round hypothesis holds for $B$ decisions and
$\epsilon_t\leq\epsilon$ throughout, then
\begin{equation}
\label{eq:sks-cumulative-main}
\sum_{t=1}^{B}d_t\leq2\sum_{t=1}^{B}\epsilon_t\leq2B\epsilon.
\end{equation}
\end{corollary}

\begin{proof}
Sum \eqref{eq:one-step-regret} over the visited states and apply the
common upper bound on $\epsilon_t$.
\end{proof}

The comparator chooses the best reference action at each visited state.
An alternative search policy can visit different states and produce
different candidate menus. This sum therefore does not bound that policy's
advantage in final performance. The uniform estimation-error assumption is a
condition of the theorem, not a consequence of the history update.


\begin{thebibliography}{25}
\providecommand{\natexlab}[1]{#1}
\providecommand{\url}[1]{\texttt{#1}}
\expandafter\ifx\csname urlstyle\endcsname\relax
  \providecommand{\doi}[1]{doi: #1}\else
  \providecommand{\doi}{doi: \begingroup \urlstyle{rm}\Url}\fi

\bibitem[Agrawal et~al.(2026)Agrawal, Tan, Soylu, Ziems, Khare, Opsahl-Ong, Singhvi, Shandilya, Ryan, Jiang, Potts, Sen, Dimakis, Stoica, Klein, Zaharia, and Khattab]{agrawal2026gepa}
Agrawal, L.~A., Tan, S., Soylu, D., Ziems, N., Khare, R., Opsahl-Ong, K., Singhvi, A., Shandilya, H., Ryan, M.~J., Jiang, M., Potts, C., Sen, K., Dimakis, A.~G., Stoica, I., Klein, D., Zaharia, M., and Khattab, O.
\newblock {GEPA}: Reflective prompt evolution can outperform reinforcement learning.
\newblock In \emph{International Conference on Learning Representations}, 2026.

\bibitem[Cao et~al.(2026)Cao, Mao, Gonzalez, and Stoica]{cao2026ksearch}
Cao, S., Mao, Z., Gonzalez, J.~E., and Stoica, I.
\newblock {K-Search}: {LLM} kernel generation via co-evolving intrinsic world model.
\newblock \emph{arXiv preprint arXiv:2602.19128}, 2026.

\bibitem[Che \& Peng(2026)Che and Peng]{che2026kernelbrain}
Che, S. and Peng, G.
\newblock {KernelBrain}: Coarse-to-fine, budget-aware search for agentic {GPU} kernel optimization.
\newblock \emph{arXiv preprint arXiv:2608.02611}, 2026.
\newblock URL \url{https://arxiv.org/abs/2608.02611}.

\bibitem[Chen et~al.(2018{\natexlab{a}})Chen, Moreau, Jiang, Zheng, Yan, Shen, Cowan, Wang, Hu, Ceze, Guestrin, and Krishnamurthy]{chen2018tvm}
Chen, T., Moreau, T., Jiang, Z., Zheng, L., Yan, E., Shen, H., Cowan, M., Wang, L., Hu, Y., Ceze, L., Guestrin, C., and Krishnamurthy, A.
\newblock {TVM}: An automated end-to-end optimizing compiler for deep learning.
\newblock In \emph{13th USENIX Symposium on Operating Systems Design and Implementation}, pp.\  578--594, 2018{\natexlab{a}}.

\bibitem[Chen et~al.(2018{\natexlab{b}})Chen, Zheng, Yan, Jiang, Moreau, Ceze, Guestrin, and Krishnamurthy]{chen2018learning}
Chen, T., Zheng, L., Yan, E., Jiang, Z., Moreau, T., Ceze, L., Guestrin, C., and Krishnamurthy, A.
\newblock Learning to optimize tensor programs.
\newblock In \emph{Advances in Neural Information Processing Systems}, volume~31, pp.\  3389--3400, 2018{\natexlab{b}}.
\newblock URL \url{https://arxiv.org/abs/1805.08166}.

\bibitem[Cheng et~al.(2026)Cheng, Wang, Khuu, Saroufim, Chi, Wang, and Isaacson]{cheng2026kernelagent}
Cheng, K., Wang, L., Khuu, J., Saroufim, M., Chi, W., Wang, J., and Isaacson, J.
\newblock {KernelAgent}: Hardware-guided {GPU} kernel optimization via multi-agent orchestration.
\newblock \href{https://pytorch.org/blog/kernelagent-hardware-guided-gpu-kernel-optimization-via-multi-agent-orchestration/}{{PyTorch} Blog}, March 2026.

\bibitem[Dai et~al.(2026)Dai, Wu, Yu, Gao, Li, Jiang, Lou, Song, Yu, Chen, Ma, Zhang, Liu, Wang, Liu, and Zhou]{dai2026cudaagent}
Dai, W., Wu, H., Yu, Q., Gao, H.-a., Li, J., Jiang, C., Lou, W., Song, Y., Yu, H., Chen, J., Ma, W.-Y., Zhang, Y.-Q., Liu, J., Wang, M., Liu, X., and Zhou, H.
\newblock {CUDA Agent}: Large-scale agentic {RL} for high-performance {CUDA} kernel generation.
\newblock \emph{arXiv preprint arXiv:2602.24286}, 2026.

\bibitem[Dao et~al.(2022)Dao, Fu, Ermon, Rudra, and R{\'e}]{dao2022flashattention}
Dao, T., Fu, D., Ermon, S., Rudra, A., and R{\'e}, C.
\newblock {FlashAttention}: Fast and memory-efficient exact attention with {IO}-awareness.
\newblock In \emph{Advances in Neural Information Processing Systems}, volume~35, pp.\  16344--16359, 2022.
\newblock \doi{10.52202/068431-1189}.

\bibitem[Guo et~al.(2026)Guo, Lu, Ma, Gao, Ye, Zhang, and Lin]{guo2026specgen}
Guo, J., Lu, S., Ma, T., Gao, W., Ye, Z., Zhang, X., and Lin, D.
\newblock {SpecGen}: Accelerating agentic kernel optimization with speculative generation.
\newblock \emph{arXiv preprint arXiv:2606.17518}, 2026.

\bibitem[Jaber \& Jaber(2026)Jaber and Jaber]{jaber2026autokernel}
Jaber, J. and Jaber, O.
\newblock {AutoKernel}: Autonomous {GPU} kernel optimization via iterative agent-driven search.
\newblock \emph{arXiv preprint arXiv:2603.21331}, 2026.
\newblock URL \url{https://arxiv.org/abs/2603.21331}.

\bibitem[Jia et~al.(2019)Jia, Padon, Thomas, Warszawski, Zaharia, and Aiken]{jia2019taso}
Jia, Z., Padon, O., Thomas, J., Warszawski, T., Zaharia, M., and Aiken, A.
\newblock {TASO}: Optimizing deep learning computation with automatic generation of graph substitutions.
\newblock In \emph{Proceedings of the 27th ACM Symposium on Operating Systems Principles}, pp.\  47--62. Association for Computing Machinery, 2019.
\newblock \doi{10.1145/3341301.3359630}.

\bibitem[Li et~al.(2026)Li, Sun, Wang, Li, and Shum]{li2026cudal1}
Li, X., Sun, X., Wang, A., Li, J., and Shum, C.
\newblock {CUDA-L1}: Improving {CUDA} optimization via contrastive reinforcement learning.
\newblock In \emph{International Conference on Learning Representations}, 2026.

\bibitem[Liao et~al.(2026)Liao, Qin, Wang, Golden, Kuchnik, Yetim, Xiao, Ang, Fu, He, Hsia, Jiang, Levenstein, Li, Li, Mathews, Puvvada, Shi, Yan, Yu, Pashkevich, Steiner, Wu, and Liu]{liao2026kernelevolve}
Liao, G., Qin, H., Wang, Y., Golden, A., Kuchnik, M., Yetim, Y., Xiao, R., Ang, J.~J., Fu, C., He, Y., Hsia, S., Jiang, Z., Levenstein, R., Li, D., Li, L., Mathews, A., Puvvada, V., Shi, F., Yan, N., Yu, X., Pashkevich, U., Steiner, M., Wu, C.-J., and Liu, G.
\newblock {KernelEvolve}: Scaling agentic kernel coding for heterogeneous {AI} accelerators at {Meta}.
\newblock In \emph{2026 ACM/IEEE 53rd Annual International Symposium on Computer Architecture (ISCA)}, pp.\  733--747. IEEE, 2026.
\newblock \doi{10.1109/ISCA66397.2026.00063}.

\bibitem[Liu et~al.(2026)Liu, Agarwal, Maheswaran, Cemri, Li, Mang, Naren, Boneh, Cheng, Pan, Du, Keutzer, Cheung, Dimakis, Sen, Zaharia, and Stoica]{liu2026evox}
Liu, S., Agarwal, S., Maheswaran, M., Cemri, M., Li, Z., Mang, Q., Naren, A., Boneh, E., Cheng, A., Pan, M.~Z., Du, A., Keutzer, K., Cheung, A., Dimakis, A.~G., Sen, K., Zaharia, M., and Stoica, I.
\newblock {EvoX}: Meta-evolution for automated discovery, 2026.
\newblock URL \url{https://arxiv.org/abs/2602.23413}.

\bibitem[Ouyang et~al.(2025)Ouyang, Guo, Arora, Zhang, Hu, Re, and Mirhoseini]{ouyang2025kernelbench}
Ouyang, A., Guo, S., Arora, S., Zhang, A.~L., Hu, W., Re, C., and Mirhoseini, A.
\newblock {KernelBench}: Can {LLM}s write efficient {GPU} kernels?
\newblock In \emph{Proceedings of the 42nd International Conference on Machine Learning}, volume 267 of \emph{Proceedings of Machine Learning Research}, pp.\  47356--47415, 2025.

\bibitem[Poddar et~al.(2026)Poddar, Prasad, Samanta, Chakraborty, Goyal, and Rathaur]{poddar2026kernelopt}
Poddar, A., Prasad, S., Samanta, A., Chakraborty, S., Goyal, V., and Rathaur, R.~S.
\newblock {KernelOPT}: Dispatch-aware agentic search for {GPU} kernel optimization.
\newblock \emph{arXiv preprint arXiv:2609.30059}, 2026.
\newblock URL \url{https://arxiv.org/abs/2609.30059}.

\bibitem[Ran et~al.(2026)Ran, Xie, Ji, Liu, Wu, Cao, Guo, Yu, Li, Hu, Yang, and Xie]{ran2026kernelband}
Ran, D., Xie, S., Ji, M., Liu, A., Wu, M., Cao, Y., Guo, Y., Yu, H., Li, L., Hu, Y., Yang, W., and Xie, T.
\newblock {KernelBand}: Steering {LLM}-based kernel optimization via hardware-aware multi-armed bandits.
\newblock In \emph{Proceedings of the 43rd International Conference on Machine Learning}, volume 306 of \emph{Proceedings of Machine Learning Research}, pp.\  103717--103738, 2026.

\bibitem[Shao et~al.(2022)Shao, Zhou, Feng, Hou, Lai, Jin, Lin, Masuda, Yu, and Chen]{shao2022metaschedule}
Shao, J., Zhou, X., Feng, S., Hou, B., Lai, R., Jin, H., Lin, W., Masuda, M., Yu, C.~H., and Chen, T.
\newblock Tensor program optimization with probabilistic programs.
\newblock In \emph{Advances in Neural Information Processing Systems}, volume~35, pp.\  35783--35796, 2022.
\newblock URL \url{https://arxiv.org/abs/2205.13603}.

\bibitem[Tariq et~al.(2025)Tariq, Jangda, Moreira, Musuvathi, and Sorensen]{tariq2025peak}
Tariq, M.~U., Jangda, A., Moreira, A., Musuvathi, M., and Sorensen, T.
\newblock {PEAK}: A performance engineering {AI}-assistant for {GPU} kernels powered by natural language transformations.
\newblock \emph{arXiv preprint arXiv:2512.19018}, 2025.

\bibitem[Tillet et~al.(2019)Tillet, Kung, and Cox]{tillet2019triton}
Tillet, P., Kung, H.~T., and Cox, D.
\newblock {Triton}: An intermediate language and compiler for tiled neural network computations.
\newblock In \emph{Proceedings of the 3rd ACM SIGPLAN International Workshop on Machine Learning and Programming Languages}, pp.\  10--19. Association for Computing Machinery, 2019.
\newblock \doi{10.1145/3315508.3329973}.

\bibitem[Vasilache et~al.(2018)Vasilache, Zinenko, Theodoridis, Goyal, DeVito, Moses, Verdoolaege, Adams, and Cohen]{vasilache2018tensor}
Vasilache, N., Zinenko, O., Theodoridis, T., Goyal, P., DeVito, Z., Moses, W.~S., Verdoolaege, S., Adams, A., and Cohen, A.
\newblock {Tensor Comprehensions}: Framework-agnostic high-performance machine learning abstractions.
\newblock \emph{arXiv preprint arXiv:1802.04730}, 2018.
\newblock URL \url{https://arxiv.org/abs/1802.04730}.

\bibitem[Wiedemann et~al.(2026)Wiedemann, Leboutet, Paulitsch, Wofk, and Ummenhofer]{wiedemann2026kernelfoundry}
Wiedemann, N., Leboutet, Q., Paulitsch, M., Wofk, D., and Ummenhofer, B.
\newblock {KernelFoundry}: Hardware-aware evolutionary {GPU} kernel optimization.
\newblock In \emph{Proceedings of the 43rd International Conference on Machine Learning}, volume 306 of \emph{Proceedings of Machine Learning Research}, pp.\  134923--134945, 2026.

\bibitem[Wu et~al.(2025)Wu, Cheng, Liu, Shi, Ji, Ao, Velliengiri, Miao, Padon, and Jia]{wu2025mirage}
Wu, M., Cheng, X., Liu, S., Shi, C., Ji, J., Ao, M.~K., Velliengiri, P., Miao, X., Padon, O., and Jia, Z.
\newblock {Mirage}: A multi-level superoptimizer for tensor programs.
\newblock In \emph{19th USENIX Symposium on Operating Systems Design and Implementation}, pp.\  21--38. USENIX Association, 2025.
\newblock URL \url{https://www.usenix.org/conference/osdi25/presentation/wu-mengdi}.

\bibitem[Yoo et~al.(2026)Yoo, Saha, Zhu, Yu, Tang, and Park]{yoo2026mkevolve}
Yoo, J., Saha, R., Zhu, S., Yu, T., Tang, W., and Park, Y.
\newblock {MKEvolve}: A modular multi-agent framework for kernel code generation.
\newblock \emph{arXiv preprint arXiv:2607.20501}, 2026.
\newblock URL \url{https://arxiv.org/abs/2607.20501}.

\bibitem[Zheng et~al.(2020)Zheng, Jia, Sun, Wu, Yu, Haj-Ali, Wang, Yang, Zhuo, Sen, Gonzalez, and Stoica]{zheng2020ansor}
Zheng, L., Jia, C., Sun, M., Wu, Z., Yu, C.~H., Haj-Ali, A., Wang, Y., Yang, J., Zhuo, D., Sen, K., Gonzalez, J.~E., and Stoica, I.
\newblock Ansor: Generating high-performance tensor programs for deep learning.
\newblock In \emph{14th USENIX Symposium on Operating Systems Design and Implementation}, pp.\  863--879, 2020.

\end{thebibliography}
\end{document}